\PassOptionsToPackage{prologue,dvipsnames}{xcolor}
\documentclass[conference]{IEEEtran}
\IEEEoverridecommandlockouts

\usepackage{graphicx}
\usepackage{subcaption}

\usepackage{amssymb}
\usepackage{amsmath}

\usepackage[ruled, nofillcomment]{algorithm2e}
\usepackage{setspace}
\SetAlFnt{\footnotesize}        
\SetAlCapFnt{\footnotesize}     
\SetAlCapNameFnt{\footnotesize} 

\usepackage{tikz}
\usetikzlibrary{quantikz2}

\usepackage{array}
\usepackage{multirow}
\usepackage{booktabs}
\usepackage{makecell}
\usepackage{diagbox}

\usepackage{amsthm}
\theoremstyle{plain}
\newtheorem{theorem}{Theorem}
\newtheorem{lemma}[theorem]{Lemma}
\newtheorem{proposition}[theorem]{Proposition}

\theoremstyle{definition}
\newtheorem{definition}{Definition}

\theoremstyle{remark}

\usepackage{xspace}

\newcommand{\etal}{\textit{et al.}\xspace}

\newcommand{\bb}{B\&B\xspace}

\newcommand{\poqita}{POQitA\xspace}
\newcommand{\qsynth}{Q-Synth\xspace}
\newcommand{\sabre}{SABRE\xspace}

\newcommand{\qcec}{QCEC\xspace}
\newcommand{\qiskit}{Qiskit\xspace}
\newcommand{\falcon}{Falcon\xspace}
\newcommand{\sycamore}{Sycamore\xspace}

\newcommand{\qm}{QM\xspace}
\newcommand{\SWAP}{SWAP\xspace}  
\newcommand{\cnot}{CNOT\xspace}
\newcommand{\sat}{SAT\xspace}
\newcommand{\mpi}{MPI\xspace}

\DeclareMathOperator{\lb}{lb}
\DeclareMathOperator{\ub}{ub}

\usepackage[colorlinks=true, linkcolor=Fuchsia, citecolor=Fuchsia, urlcolor=Blue]{hyperref}

\usepackage{fancyhdr}
\fancypagestyle{preprint}{
    \fancyhf{}
    \fancyfoot[L]{\footnotesize\itshape Preprint}

}

\newif\ifanonymous
\anonymousfalse 

\newif\ifpreprint
\preprinttrue 
\ifpreprint
\fi

\begin{document}

\bstctlcite{IEEEexample:BSTcontrol}

\title{
POQitA: A Scalable Parallel Branch-and-Bound for SWAP-Optimal Qubit Mapping
}

\ifanonymous
\author{\IEEEauthorblockN{Anonymized}}
\else
\author{\IEEEauthorblockN{Jean-Philippe Valois and Nouredine Melab}
\IEEEauthorblockA{Univ. Lille, CNRS, Inria, Centrale Lille, UMR 9189 CRIStAL, F-59000 Lille, France\\
\{jean-philippe.valois, nouredine.melab\}@univ-lille.fr}}
\fi

\maketitle

\ifpreprint
    \thispagestyle{preprint}
\fi

\begin{abstract}
Limited connectivity in Noisy Intermediate-Scale Quantum (NISQ) processors requires inserting SWAP gates to make two-qubit interactions executable. These additional gates increase exposure to errors, making SWAP minimization important for circuit reliability. Yet exact Qubit Mapping (QM) remains computationally demanding, with Satisfiability (SAT)-based solvers outperforming earlier Branch-and-Bound (B\&B) approaches.
This paper introduces POQitA, a parallel B\&B solver for minimum-SWAP QM that combines problem-specific branching, bounding, and fathoming with asynchronous parallel search. Its novel head--tail bound pairs assignment-dependent distance estimates with lower bounds on downstream subcircuits, precomputed and progressively strengthened by a tail-oracle ladder. The parallel architecture exploits receiver-initiated work stealing, private transposition tables, and parallel tail-oracle construction across up to 256 cores.
Experiments on 48 instances covering twelve circuit families and two NISQ devices show that POQitA certifies 67\% of instances on one core, compared with 52\% for a state-of-the-art SAT-based exact solver under the same per-instance wall-clock budget. The certification rate rises to 81\% with 16 processes and 85\% with 256 processes, including 19 optimality certificates not obtained by either competing exact solver within that budget. On two challenging instances, strong-scaling experiments yield superlinear search-phase speedups of 616$\times$ and 862$\times$ at 256 processes, driven by reduced search work. Coordination overhead remains below 1\% of total process-time.
These results show that specialized B\&B can outperform SAT-based solvers for exact QM even sequentially, while high-performance parallelization further extends the reach of optimality certification.
\end{abstract}



\section{Introduction}
\label{sec:introduction}

Quantum computers of the current generation operate in the Noisy Intermediate-Scale Quantum (NISQ) regime~\cite{preskill2018quantum}, characterized by a limited number of physical qubits, imperfect gates, and restricted connectivity.
In particular, two-qubit gates can only act between adjacent physical qubits in the device's coupling graph.
Executing a quantum circuit therefore requires assigning its logical qubits to physical ones and inserting \SWAP gates as needed to satisfy these connectivity constraints.
Each inserted \SWAP increases the gate count of an already noisy computation, motivating the minimization of \SWAP insertions.
This is the minimum-\SWAP variant of qubit mapping (\qm), a central step in quantum compilation.
Compilers typically rely on heuristics that run quickly but may produce solutions far from optimal~\cite{tan2021queko}.
Exact solvers instead certify optimal \SWAP counts, providing reference solutions for evaluating these heuristics, although their applicability remains limited to relatively small circuits.
Most exact approaches formulate \qm as a satisfiability (\sat, MaxSAT, SMT) or integer-programming problem, delegating the search to a general-purpose solver.
Alternatively, problem-specific tree-search methods, notably Branch-and-Bound (\bb), explore the solution space directly using specialized operators.
Prior to this work, satisfiability-based approaches certified the most \qm instances to optimality.
Existing \bb approaches, in contrast, certify substantially fewer instances, with the design of effective bounding operators posing a central difficulty.

This paper shows that the limited reach of previous \bb solvers is not inherent to the paradigm: carefully designed search operators can make \bb competitive with established \sat-based approaches.
We introduce \poqita (Parallel Optimal QubIT mApping), an exact \bb solver for minimum-\SWAP \qm that combines problem-specific branching, bounding, and fathoming operators.
On the benchmark suite evaluated in this work, its sequential implementation certifies more optima within the same wall-clock budget than the previously leading \sat-based exact solver.
An asynchronous parallelization based on work stealing extends execution from one core to a full compute node, further increasing the number of certified optima.
Together, these results establish \poqita as a state-of-the-art exact \qm solver and highlight how high-performance parallel search builds on problem-specific algorithmic advances.

Our contributions are threefold.
\begin{itemize}
\item An exact \bb solver for minimum-\SWAP \qm, integrating problem-specific branching and fathoming operators with a new head-tail bound supported by a tail-oracle ladder.
We establish the soundness of its pruning rules.
\item An asynchronous multi-pool parallelization with receiver-initiated work stealing, including parallel construction of the tail-oracle ladder that produces identical bounds independently of the process count.
\item An experimental evaluation on 48 instances across two NISQ devices, comparing \poqita at one, 16, and 256 processes on a single compute node against two published exact solvers and a production heuristic.
A complementary strong-scaling study and execution-time profile quantify the benefits and limitations of parallel execution.
\end{itemize}

The remainder of this paper is organized as follows.
Section~\ref{sec:statement} formalizes minimum-\SWAP \qm and reviews related work.
Section~\ref{sec:framework} presents \poqita's pipeline, problem-specific \bb solver, and asynchronous parallelization.
Section~\ref{sec:evaluation} reports the comparative evaluation and strong-scaling analysis, while Section~\ref{sec:conclusion} summarizes the findings and outlines future directions.

\section{Background and Related Work}
\label{sec:statement}

\begin{figure*}[t]
  \centering
    \centering
    \begin{subfigure}[b]{.2\textwidth}
      \centering
      \input{figures/fig1a_circuit}
      \caption{Logical circuit}
      \label{fig:qls-circuit}
    \end{subfigure}\hfill
    \begin{subfigure}[b]{.18\textwidth}
      \centering
      \raisebox{.5\height}{\scalebox{.75}{
      \includegraphics{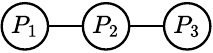}}}
      \caption{Coupling graph}
      \label{fig:qls-device}
    \end{subfigure}\hfill
  \begin{subfigure}[b]{.31\textwidth}
    \centering
    \input{figures/fig1c_suboptimal}
    \caption{A compiled circuit with two \SWAP{}s}
    \label{fig:qls-suboptimal}
  \end{subfigure}\hfill
  \begin{subfigure}[b]{.30\textwidth}
    \centering
    \input{figures/fig1d_optimal}
    \caption{A \SWAP-optimal compiled circuit}
    \label{fig:qls-optimal}
  \end{subfigure}
  \caption{Qubit mapping of a three-qubit circuit on a path coupling graph.
    Both compiled circuits use the initial assignment $q_i \mapsto P_i$: (c) inserts two \SWAP{}s, whereas (d) inserts one by moving $q_3$ rather than $q_1$ before the second \cnot, allowing the final \cnot to execute without another \SWAP.
    At least one \SWAP is necessary for any initial assignment because the circuit's triangular interaction graph cannot be embedded in the path.
    Labels at the right indicate the final logical-qubit positions.}
  \label{fig:qls-example}
\end{figure*}

Quantum circuits represent quantum algorithms as sequences of single- and two-qubit gates acting on logical qubits $q_1, \dots, q_n$.
In this work, only the qubits involved in each gate and their execution order are relevant, rather than the computation performed by the circuit.
We assume the input circuit has been expressed using single-qubit gates and \cnot operations, which form a universal gate set~\cite{barenco1995elementary}.
Figure~\ref{fig:qls-example}(\subref{fig:qls-circuit}) illustrates a three-qubit circuit.
On a NISQ device, physical qubits $P_1, \dots, P_N$ are subject to imperfect gates and decoherence, causing circuit error rates to generally increase with gate count and depth.
Furthermore, two-qubit gates can only act between adjacent physical qubits in the device's coupling graph (Fig.~\ref{fig:qls-example}(\subref{fig:qls-device})).

Executing a circuit on such a device requires assigning logical qubits to physical ones and inserting \SWAP gates whenever a \cnot would otherwise involve non-adjacent physical qubits (Fig.~\ref{fig:qls-example}(\subref{fig:qls-suboptimal})~and~(\subref{fig:qls-optimal})).
Each \SWAP exchanges the states of two adjacent physical qubits, allowing the assignment to evolve until the gate becomes executable.
Following the compiler literature~\cite{li2019sabre}, this compilation step is called \emph{qubit mapping} (\qm), also known as quantum layout synthesis~\cite{lin2023scalable, shaik2024qsynth} or qubit allocation~\cite{siraichi2018qubit}.
\qm thus involves two coupled decisions: the \emph{initial qubit assignment}, which places every logical qubit on a physical one before execution, and \emph{\SWAP scheduling}, which determines which \SWAP{}s to insert and where in the gate sequence.
The resulting \emph{compiled circuit} operates on physical qubits, respects the device's coupling graph, and preserves the computation of the input circuit.

Each inserted \SWAP increases the gate count of the compiled circuit, as it is typically implemented using three \cnot gates.
\qm therefore seeks to minimize a proxy for execution errors, typically the number of inserted \SWAP{}s or the depth of the compiled circuit.
Since two-qubit gates are typically an order of magnitude noisier than single-qubit gates on current devices~\cite{tannu2019not}, minimizing the \SWAP count directly limits the additional two-qubit-gate overhead.
In this work, \emph{optimal} \qm specifically refers to minimizing the number of inserted \SWAP{}s, as illustrated in Fig.~\ref{fig:qls-example}(\subref{fig:qls-optimal}); depth optimization is discussed in Section~\ref{sec:conclusion}.

The problem addressed in this paper is the following.
\begin{definition}[Minimum-\SWAP qubit mapping]
\label{def:qls}
An instance $(C, G)$ consists of a circuit $C$ of single- and two-qubit gates over logical qubits $Q = \{q_1, \dots, q_n\}$, and a connected, undirected coupling graph $G = (P, E)$ over physical qubits $P = \{P_1, \dots, P_N\}$, with $N \geq n$.
Gates acting on the same logical qubit must preserve their relative order, as specified by the dependency relation $\prec$.
A solution consists of an \emph{initial qubit assignment}, an injective mapping $\pi_0 \colon Q \to P$, and a \emph{\SWAP schedule} $\sigma$ containing all gates of $C$ in an order consistent with $\prec$, interleaved with \SWAP operations along edges of $E$.
Each \SWAP on $\{P_a, P_b\} \in E$ exchanges the logical qubits assigned to its endpoints (or moves a qubit to an unassigned endpoint if $N > n$), thereby updating the current assignment $\pi$.
A solution is feasible if every two-qubit gate acts on adjacent physical qubits when executed in $\sigma$.
The resulting \emph{compiled circuit} is $\sigma$ expressed over physical qubits.
The objective is to minimize the number of inserted \SWAP{}s.
\end{definition}
Minimum-\SWAP \qm is NP-hard, since even its \SWAP-free decision variant---determining whether an initial assignment exists that makes every two-qubit gate executable without inserting any \SWAP{}s---is NP-complete by reduction from subgraph isomorphism~\cite{siraichi2018qubit}.

Prior work on \qm can be classified along two axes: heuristic versus exact approaches, and methods addressing only the initial qubit assignment versus those jointly optimizing assignment and \SWAP scheduling.
Heuristics for the initial assignment include a parallel memetic algorithm~\cite{rouze2025parallel} and GraMA, which formulates assignment as a quadratic assignment problem with error-aware cost matrices~\cite{piao2026grama}.
Heuristics addressing the full problem include compiler mappers such as \sabre~\cite{li2019sabre}, LightSABRE---its implementation in \qiskit~\cite{zou2024lightsabre}---and the A*-based mapper of QMAP~\cite{zulehner2019mapping}.
Exact methods restricted to static qubit assignment optimize interaction-based placement objectives through \bb~\cite{zhu2020exact, valois2026efficient, valois2026hierarchical}, including recent device-aware approaches~\cite{kaya2026graphaware}.
For the full problem, most exact methods jointly encode assignment and \SWAP scheduling for generic optimization engines: \sat in \qsynth~\cite{shaik2024qsynth}, MaxSAT~\cite{molavi2022qubit}, SMT in OLSQ2~\cite{lin2023scalable}, and integer programming~\cite{nannicini2023optimal}.
Two notable exceptions rely on tree search: TOQM, an A*-based search for time-optimal qubit mapping~\cite{zhang2021time}, and the sequential \bb of Luteberget \etal~\cite{luteberget2025exact}, the closest predecessor to \poqita.

Exact solvers provide the certified optima needed to evaluate \qm heuristics~\cite{tan2021queko, ping2025qubikos}.
Nevertheless, exact methods rely predominantly on generic optimization engines, with dedicated tree-search approaches remaining rare.

Parallel \bb has been extensively studied for combinatorial optimization~\cite{crainic2006parallelbb, gmys2020pfsp}, but most contributions focus on generic problems rather than applications such as \qm.
Valois \etal~\cite{valois2026efficient} proposed a parallel \bb solver addressing only the initial qubit assignment, without \SWAP scheduling.
\sat-based solvers generally rely on parallelization strategies such as portfolios or search-space splitting~\cite{hamadi2009manysat, heule2016cubeconquer}, whereas a \bb search tree naturally decomposes into subtrees that can be explored independently, making it particularly suitable for parallel exact search.
To the best of our knowledge, \poqita is the first parallel \bb solver addressing the complete \qm problem, and the first \bb solver to outperform the \sat-based state of the art in the number of certified optima.

\section{The \poqita Framework}
\label{sec:framework}
This section presents \poqita in three parts.
Section~\ref{subsec:framework-pipeline} provides an overview of its execution pipeline, while
Sections~\ref{subsec:framework-bb_for_qls} and~\ref{subsec:framework-parallelization} detail the
sequential \bb solver and its parallelization, respectively.

\subsection{Overview of the POQitA Pipeline}
\label{subsec:framework-pipeline}

\begin{figure*}[t]
  \centering
  \includegraphics[width=.82\textwidth]{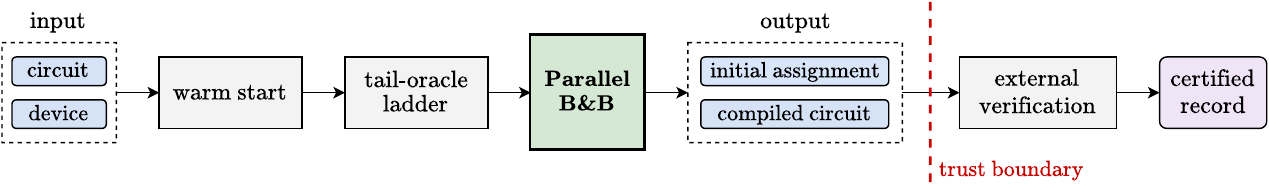}
  \caption{The \poqita execution pipeline. A record is certified only after external
  verification.}
  \label{fig:pipeline}
\end{figure*}

Figure~\ref{fig:pipeline} illustrates the \poqita pipeline, from a problem instance to a certified record. A warm start and lower-bound computation prepare the parallel \bb search, whose output undergoes independent verification.

\emph{Inputs.} Each instance consists of a quantum circuit, represented as an ordered sequence of operations in a fixed gate basis, and a target device, represented by its coupling graph.
\poqita precomputes pairwise shortest-path distances and the graph diameter, and enumerates device automorphisms when feasible to prune symmetric initial placements, falling back to the identity if enumeration is capped.

\emph{Warm start.} The \sabre heuristic~\cite{li2019sabre} provides a \emph{witness} in seconds: a feasible compiled circuit and its initial assignment, with \SWAP count $W$.
After checking its two-qubit interaction and \SWAP schedule against the input and recomputing its \SWAP count, \poqita sets $\ub=W$ and searches only for strictly cheaper solutions.
Warm-start quality affects search efficiency, not correctness.

\emph{Tail-oracle ladder.} A preliminary embedding-chain bound can certify the witness optimal if it reaches $W$, in which case the ladder is skipped.
Otherwise, the tail-oracle ladder of Section~\ref{subsec:framework-bb_for_qls} constructs assignment-independent lower bounds for each gate's dependent gates under a fixed node budget.
These strengthen the per-node bound and, together with the embedding-chain bound, determine the root lower bound $\lb$.
If $\lb$ reaches $W$, optimality is certified without expanding the main search tree; such instances are \emph{root-certified}.

\emph{Parallel \bb.} The main search runs on $p$ processes, each exploring a private subproblem pool with the sequential \bb solver.
Without shared search state, processes coordinate through asynchronous work stealing, incumbent broadcasts, and termination detection (Section~\ref{subsec:framework-parallelization}).

\emph{Output.} Each run reports \textsc{opt} when all solutions cheaper than the incumbent have been ruled out, or \textsc{timeout} with lower and upper bounds otherwise.
The report includes the compiled circuit and initial assignment for any improved incumbent; if the initial witness remains best, an \textsc{opt} verdict certifies that witness.

\emph{External verification and certified record.} Outside the trust boundary of Fig.~\ref{fig:pipeline}, an external tool independent of \poqita verifies the reported solution using only the input instance and run artifacts.
It recomputes the \SWAP count of the reported solution (the improved circuit or initial witness) against the stated value and verifies functional equivalence using \qcec~\cite{burgholzer2021qcec}.
Only runs passing these checks become certified records; optimality also relies on sound and exhaustive \bb search.

\subsection{Branch-and-Bound for Minimum-\SWAP \qm}
\label{subsec:framework-bb_for_qls}

The sequential engine of \poqita applies \bb to a search tree of partial compiled circuits.
Each node $v$ represents a partial circuit characterized by a possibly incomplete qubit assignment $\pi_v$, the two-qubit gates executed so far, and the inserted \SWAP{}s, whose number $s(v)$ defines the node's cost.
Single-qubit gates are preserved during circuit emission but do not induce branching decisions.
A node that has executed every two-qubit gate represents a feasible solution of Definition~\ref{def:qls}, with cost $s(v)$.
Expanding a node generates children, each extending the partial circuit by one branching decision.
At a node $v$, a two-qubit gate is \emph{pending} if it has not yet been executed.
A pending gate is \emph{ready} when all preceding two-qubit gates on its two logical qubits have been executed, although qubit placement or \SWAP{}s may still be needed to make it executable.
The incumbent upper bound $\ub$ is initialized before the search, as described in Section~\ref{subsec:framework-pipeline}.
Algorithm~\ref{alg:expand} summarizes node expansion, whose operators are detailed below.

\begin{algorithm}[t]
\caption{Expansion of a search node $v$ in the sequential \bb solver.}
\label{alg:expand}
\KwIn{a node $v$ with $s(v)+h(v)<\ub$; the incumbent $\ub$; the transposition table $T$}
\KwOut{the surviving children, ordered for depth-first exploration; possibly updated incumbent and solution}
$D \gets \emptyset$ \tcp*{branching decisions}
$K \gets \emptyset$ \tcp*{surviving children}
\ForEach{ready two-qubit gate $g$ with an unassigned qubit}{
  \eIf{both qubits are unassigned}{
    add to $D$ placements on each free edge, in both orientations, up to automorphisms at the empty root\;
  }{
    add to $D$ placements of the unassigned qubit on each free neighbor of the assigned qubit\;
  }
}
\If{$s(v)+1$ is below the structural cap}{
  add to $D$ one \SWAP per edge holding an assigned qubit, excluding immediate reversals and noncanonical consecutive disjoint \SWAP{}s\;
}
\ForEach{decision $d \in D$}{
  $c \gets v$ after applying $d$ and executing all newly executable ready gates\;
  $h(c) \gets$ the head-tail scan of pending gates, stopped at $\ub-s(c)$\;
  \uIf{$s(c)+h(c)\geq\ub$}{
    discard $c$ (bound fathoming)\;
  }
  \uElseIf{$T$ holds the state of $c$ at cost $\leq s(c)$}{
    discard $c$ (table fathoming)\;
  }
  \Else{
    record the state of $c$ in $T$ at cost $s(c)$\;
    \eIf{$c$ has executed every two-qubit gate}{
      update $\ub \gets s(c)$ and retain $c$ as the incumbent solution\;
    }{
      add $c$ to $K$\;
    }
  }
}
sort $K$ by the selection priorities of the sequential \bb\;
return $K$\;
\end{algorithm}

\emph{Branching.} The search branches on two types of decisions: a \SWAP child exchanges the states of adjacent physical qubits, updating the current assignment, while a placement child assigns unassigned logical qubits of a ready gate so that it can execute.
If both qubits are unassigned, the algorithm considers both orientations of every unoccupied edge of the coupling graph; if only one is unassigned, it is placed at each unoccupied neighbor of its assigned partner.
These placement alternatives are considered for every ready gate with an unassigned qubit.
When no feasible placement exists, the gate generates no placement child at that node, but subsequent \SWAP decisions may make its execution possible.
When both qubits of a ready gate are already assigned and adjacent, the gate is executed immediately without branching or additional \SWAP{}s.
Since this execution does not modify the assignment, postponing it cannot reduce the number of required \SWAP{}s.
The search therefore starts with an empty assignment and places qubits only when required to execute a gate, avoiding the enumeration of numerous, often symmetric, initial assignments.
Following the formulation of Luteberget \etal~\cite{luteberget2025exact}, this \emph{lazy assignment} strategy allows the initial assignment to be reconstructed during circuit emission rather than enumerated at the root.
Coupling-graph automorphisms further eliminate symmetric placements at the empty root.

\emph{Selection.} The search tree is explored depth-first, maintaining a stack of levels whose surviving children are sorted by priority.
\SWAP children and placements for the earliest ready gate are prioritized over placements for later ready gates.
Within each group, children are ordered by increasing lower bound $s+h$, with ties broken by smaller $h$.
Remaining ties are resolved by a separate heuristic score based on placement suitability and pending-gate distances, then by the number of executed two-qubit gates (higher first).
This ordering favors promising branches while preserving completeness through backtracking.

\emph{Bounding.} Each node $v$ has a lower bound $s(v) + h(v)$, where $h(v)$ bounds the number of additional \SWAP{}s required to complete its partial circuit.
The proposed bounding procedure combines the \emph{head-tail bound} $h(v)$ with a table of lower bounds constructed by the \emph{tail-oracle ladder}.
For any two-qubit gate $g$, let $\mathrm{cone}(g)$ denote the set of two-qubit gates that depend on $g$, directly or transitively.
This set forms a separate instance of Definition~\ref{def:qls} with a free initial qubit assignment, and $\mathrm{tail}(g)$ denotes a lower bound on its optimal \SWAP count, obtained from the table.
For a node $v$, let $d_{\pi_v}(g)$ be the distance in the coupling graph between the physical qubits holding the two qubits of $g$ under the current assignment $\pi_v$, with $(d_{\pi_v}(g) - 1)^{+} = 0$ if either qubit remains unassigned.
The head-tail bound takes the maximum over all pending gates, including those not yet ready:
\begin{equation}
  h(v) = \max_{g\ \mathrm{pending}} \big[(d_{\pi_v}(g) - 1)^{+} + \mathrm{tail}(g)\big].
  \label{eq:headtail}
\end{equation}
We set $h(v)=0$ when no two-qubit gate remains pending.
For each pending gate $g$, the \emph{head} bounds the \SWAP{}s needed to make its qubits adjacent starting from the current assignment, while the \emph{tail} bounds those needed after executing $g$ to complete the dependent gates.
Since these two contributions concern disjoint portions of any completion, their sum provides a valid lower bound, as established by Lemma~\ref{lem:headtail}.
The scan computing $h(v)$ stops once its partial maximum reaches $\ub - s(v)$, since the node can then be pruned.
The bound is typically tighter deeper in the search tree, where the remaining cones are smaller and their table entries more often exact; near the root, larger cones may provide only conservative lower bounds.

\emph{The tail-oracle ladder.} Before the main search, each distinct nonempty cone is treated as a separate instance with a free initial assignment and solved using the same \bb, starting with the smallest cones.
Each solve is subject to a node budget: a completed solve yields the exact optimum, while a budget-limited solve returns a certified lower bound; the resulting value is stored for every gate sharing that cone.
Each cone solve also uses the head-tail bound, exploiting previously computed entries for smaller, nested cones, so the table progressively strengthens itself.
The node budget increases across geometrically growing tiers, until the final tier is reached, the global budget is exhausted, or a tier produces no new exact solves.
Both the cone solves and the root of the main search additionally use an \emph{embedding-chain bound}.
This bound scans consecutive pending gates, extending their interaction graph until it cannot be embedded into the coupling graph, as determined by a subgraph-isomorphism test, then restarts from the gate causing the failure.
A restart raises the bound by one only when the gates preceding it in the dependency order, back to the previous restart, cannot be embedded together with it.
If the chain breaks but no restart satisfies this condition, the bound is one.
The ladder's \bb budgets are measured in expanded search nodes rather than wall-clock time, ensuring deterministic table construction for a fixed instance.

\begin{lemma}[Admissibility of the head-tail bound]
\label{lem:headtail}
For any node $v$ and pending gate $g$, every completion of $v$ requires at least $(d_{\pi_v}(g) - 1)^{+}$ \SWAP{}s before executing $g$ and at least $\mathrm{tail}(g)$ \SWAP{}s afterward.
Consequently, $s(v) + h(v)$ is a lower bound on the cost of any solution descending from $v$.
\end{lemma}

\emph{Fathoming.} Four complementary rules prune the search tree, as summarized in Algorithm~\ref{alg:expand}.
First, \emph{bound fathoming} discards any node $v$ satisfying $s(v) + h(v) \geq \ub$, both at construction and when selected for expansion, since the incumbent may have improved in the meantime.
With $\ub$ initialized to $W$, this rule accounts for most of the pruning.
Second, a \emph{transposition table} records the lowest cost at which each state, defined by the current qubit assignment and the set of executed gates, has been reached, discarding subsequent arrivals at equal or greater cost.
The soundness arguments assume collision-free state identification; the implementation uses 128-bit Zobrist fingerprints~\cite{zobrist1990hashing}, for which collisions are negligibly probable.
Third, \emph{move pruning} eliminates immediate \SWAP reversals and enforces a non-decreasing edge order among consecutive \SWAP{}s on disjoint edges, retaining a canonical ordering for interchangeable operations.
This restriction resets after every gate execution.
Finally, a \emph{structural cap} limits the \SWAP count to below the product of the number of two-qubit gates and the coupling-graph diameter.
Since routing every gate along a shortest path yields a feasible solution below this cap, no optimal solution can reach it.
The cap is effectively inactive in warm-started runs but ensures that the unseeded cone solves of the oracle ladder remain finite.

The second and third rules require a joint soundness argument because the transposition table does not record the \SWAP history relevant to move pruning.
Two nodes may have the same qubit assignment and executed gates, yet permit different next \SWAP{}s: a move forbidden by the canonical ordering after one arrival may be allowed after the other.
Discarding a higher-cost arrival could therefore appear to eliminate a continuation unavailable from the retained node.
The following theorem establishes that, because the ordering constraint resets after each gate execution, such a continuation can be recovered by rewriting the final \SWAP run leading to the retained arrival without increasing its cost.

\begin{theorem}[Run merge]
\label{thm:runmerge}
Suppose consecutive \SWAP{}s are generated in canonical order, with the ordering constraint reset after each gate execution.
Then a node reaching a previously recorded state at equal or greater cost can be discarded without losing an optimal solution.
\end{theorem}

\begin{proposition}[Every exit is a certificate]
\label{prop:certificate}
If the search is exhausted, the incumbent is optimal: either the circuit emitted by the solver, if an improvement over $W$ was found, or the initial witness otherwise.
Optimality is also certified when the incumbent meets the admissible root lower bound, without requiring exhaustive exploration of the search tree.
On timeout, the minimum of the incumbent and the lowest bound $s(v) + h(v)$ over all open nodes is a lower bound on the optimal \SWAP count.
\end{proposition}
Proof sketches for Lemma~\ref{lem:headtail}, Theorem~\ref{thm:runmerge}, and Proposition~\ref{prop:certificate} are provided in Appendix~\ref{app:proofs}.

\subsection{Parallelization}
\label{subsec:framework-parallelization}


\emph{Design.} The parallel \bb runs $p$ instances of the sequential solver within a single compute node, one process per core.
Each process maintains a private pool of subtrees and transposition table, and computes bounds locally; Algorithm~\ref{alg:worker} outlines its execution loop.
The irregular structure of the search tree motivates this design: sibling subtrees can differ in size by orders of magnitude, making static partitioning prone to severe load imbalance.
Parallelism thus provides two complementary benefits: increased node-expansion throughput and greater aggregate transposition-table capacity, potentially improving pruning efficiency.

\emph{Initial distribution.} The first process expands the upper levels of the search tree breadth-first, starting from the automorphism-reduced root and following the child ordering of the sequential solver, until the frontier contains a fixed number of subtrees per process.
These subtrees are distributed round-robin among the processes, avoiding the assignment of contiguous portions of the frontier to the same process.
Each subtree is transferred with its root node and the sequence of operations leading to it, allowing the receiving process to explore it independently.

\emph{Work stealing.} Load balancing is receiver-initiated, following the principles of parallel depth-first search~\cite{rao1987pdfs1} and work stealing~\cite{blumofe1999workstealing}.
When its local pool becomes empty, a process requests work from other processes, one at a time, in a randomized sweep.
The victim transfers subtrees from the shallow end of its pool, where larger subtrees are expected, while continuing to explore from the deep end.
It transfers half of its available subtrees beyond a small local reserve, subject to a maximum transfer limit, or refuses the request if no work can be spared.
Upon rejection, the idle process contacts the next victim; if an entire sweep yields no work, it backs off before retrying.
Requests are handled within the search loop, which polls for incoming messages after a fixed number of node expansions and whenever the local pool becomes empty.

\emph{Incumbent broadcast.} During the main search, whenever a process finds a strictly better solution, it broadcasts the new incumbent upper bound to all processes and sends the corresponding solution to the first process, which handles the run's outputs.
Upon reception, each process updates its incumbent and applies the tighter bound when selecting subtrees for exploration.
Since the incumbent can only decrease, delayed or out-of-order messages do not affect correctness, as a received bound either strengthens pruning or leaves the incumbent unchanged.

\emph{Termination.} Global search exhaustion requires all local work pools to be empty and no subtrees to remain in transit, conditions that no single process can verify independently.
\poqita detects this condition using the distributed termination algorithm of Dijkstra \etal in Safra's variant~\cite{dijkstra1987safra}.
A token circulates around a ring of processes, forwarded only by idle processes; initially white, it accumulates the difference between the numbers of work-creating messages sent and received.
A process that has received such a message since the token's previous visit marks it black.
A full circulation ending with a white token and a zero message count certifies global termination, including the absence of work in transit.
The search may also terminate when the incumbent reaches the root lower bound or the wall-clock budget expires.
In all cases, outstanding messages are processed before the final verdict, and the global lower bound of Proposition~\ref{prop:certificate} is computed over all remaining subtrees, including those in transit.

\emph{The oracle ladder at scale.} The tail-oracle ladder of Section~\ref{subsec:framework-bb_for_qls} is executed in parallel across all processes before the main search.
Within each budget tier, the remaining unresolved cones are distributed round-robin among processes.
Each process solves its assigned cones using the table as it stood at the beginning of the current wave, after which the results are merged by taking the maximum of each entry.
The wave repeats as long as a cone is solved to optimality or a table entry improves, before advancing to the next tier.
Each cone solve is deterministic for a given cone, node budget, and table snapshot, while the merge operation is independent of the order of contributions.
Consequently, the resulting table is identical at every process count.

\emph{Private tables.} Each process maintains its own transposition table, so duplicate-state detection is local and table accesses require neither interprocess communication nor synchronization.
States reached by different processes may therefore be explored independently, introducing redundant work without compromising correctness, since every successful table hit remains sound by Theorem~\ref{thm:runmerge}.
Conversely, each process has the same transposition-table memory budget, so aggregate capacity grows with $p$, potentially reducing repeated exploration.
Parallel exploration may also improve the incumbent earlier or later than sequential execution, affecting pruning and search effort in either direction---the well-known anomalies of parallel \bb~\cite{lai1984anomalies}.

\emph{Integrity accounting.} Every transferred subtree and every bound or solution message is accounted for by both the sender and the receiver.
At the end of the search, after all messages in transit have been processed, the aggregate send and receive counts must match exactly.
Any discrepancy invalidates the run, regardless of its verdict, and prevents it from becoming a certified record.
Together with the termination-detection protocol described above, this accounting provides an additional guarantee that no outstanding work has been overlooked, supporting the exhaustiveness of the search.

\begin{algorithm}[t]
\caption{Per-process execution loop of the parallel \bb solver.}
\label{alg:worker}
\KwIn{a private pool initialized with part of the frontier; the incumbent $\ub$; the local transposition table $T$}
\While{termination has not been announced}{
  \If{the pool is empty or the polling interval has elapsed}{
    poll incoming messages; absorb improved bounds; serve steal requests from the shallow end; enqueue received subtrees\;
  }
  \eIf{the pool is not empty}{
    $v \gets$ pop from the deep end\;
    \If{$s(v)+h(v)<\ub$}{
      $K \gets$ surviving children from Algorithm~\ref{alg:expand}, which may update $\ub$ and the incumbent solution\;
      \If{an improved solution was found during expansion}{
        broadcast $\ub$ and send the solution to the first process\;
      }
      push $K$ onto the deep end in reverse priority order\;
    }
  }{
    \lIf{holding the termination token}{forward it}
    \lIf{no steal request is outstanding}{request the next victim in a randomized sweep, with backoff}
  }
}
participate in final message draining and integrity accounting\;
\end{algorithm}

\section{Experimental Evaluation}
\label{sec:evaluation}
This section evaluates \poqita through two experiments.
Section~\ref{subsec:evaluation-setup_protocol} describes the baselines, benchmark suite, computational environment, and evaluation protocol.
Section~\ref{subsec:evaluation-experiment_1} compares optimality certification and execution time against existing solvers, while Section~\ref{subsec:evaluation-experiment_2} investigates strong scaling and its limiting factors.

\subsection{Experimental Setup and Protocol}
\label{subsec:evaluation-setup_protocol}

\subsubsection{Baselines}
\label{subsubsec:evaluation-baselines}
We compare \poqita against one heuristic mapper and two exact solvers, using the configurations described below.

\emph{\sabre}~\cite{li2019sabre} is our heuristic baseline, implemented in Rust within \qiskit~\cite{zou2024lightsabre,javadiabhari2024qiskit} and run at its highest optimization level.
We execute 100 seeds and retain the solution with the lowest \SWAP count, breaking ties by circuit depth.
The resulting circuit also provides the warm start for each \poqita run in Experiment~1.

\emph{\qsynth}~\cite{shaik2024qsynth} is the \sat-based exact baseline, which previously outperformed other optimal and near-optimal mappers.
We use its \cnot-count optimization mode for \SWAP-only layout synthesis with the sequential CDCL solver CaDiCaL, pinned to one physical core.
Since the input \cnot gates are preserved and each inserted \SWAP adds three \cnot{}s, this mode minimizes the number of inserted \SWAP{}s.
Because the internal timeout is advisory, an external hard timeout enforces the experimental budget.

\emph{Luteberget \etal}~\cite{luteberget2025exact} propose the closest prior exact \bb, also employing lazy qubit assignment.
We use its \SWAP-count optimization mode, disabling beam search and layering, on one physical core.
Unlike \poqita, this solver explores the search tree sequentially using best-first selection.

\subsubsection{Benchmarks}
\label{subsubsec:evaluation-benchmarks}
The benchmark suite comprises 48 instances covering twelve circuit families across two target devices.
Eleven families provide 22 circuits, each evaluated on both devices.
These circuits contain 7--27 logical qubits and 15--96 two-qubit gates, expressed in the basis $R_z$, $\sqrt{X}$, $X$, and \cnot.
They are drawn from \qiskit generators~\cite{javadiabhari2024qiskit}, MQT Bench~\cite{quetschlich2023mqtbench}, standard circuit generators, and RevLib~\cite{wille2008revlib}.
The devices are \falcon, IBM's 27-qubit heavy-hex coupling graph~\cite{chamberland2020heavyhex}, and \sycamore, Google's 54-qubit coupling graph~\cite{arute2019sycamore}; both are illustrated in Appendix~\ref{app:devices}.
The twelfth family consists of four device-specific QUBIKOS instances~\cite{ping2025qubikos}, two per device, whose optimal \SWAP counts of 2 and 4 are known by construction.
The suite is similar in circuit families and sizes to that of \qsynth~\cite{shaik2024qsynth} and shares the \sycamore device with that study.

\subsubsection{Configuration}
\label{subsubsec:evaluation-configuration}
\poqita is implemented in C++20, compiled with GCC~14.2 at \texttt{-O2}, and parallelized with \mpi using Open MPI~4.1.6.
The independent verification pipeline uses \qiskit~2.5.0 and \qcec~3.7.0~\cite{burgholzer2021qcec}.
\qsynth~5.1 uses CaDiCaL~1.9.5 through python-sat~1.8, and the solver of Luteberget \etal runs at its published commit with qiskit-terra~0.23.3.
Experiments use a single dual-socket compute node with two AMD EPYC~9754 processors, providing 256 physical cores and 1~TiB of memory.
Each \poqita process is bound to a separate physical core; configurations with up to 128 processes use one socket, whereas 256 processes occupy both sockets.
Single-core baseline runs use a dedicated physical core without other processes sharing its L3 cache.
Table~\ref{tab:config} lists the fixed search parameters, including the 3~GB per-process memory budget used to size the transposition tables; no parameter is tuned per instance.

\begin{table}[t]
  \caption{Key fixed parameters for \poqita and the \sabre baseline (M: $10^6$ search nodes).}
  \label{tab:config}
  \centering
  \scalebox{.85}{
  \begin{tabular}{@{}ll@{}}
    \toprule
    \textbf{Parameter} & \textbf{Value} \\
    \midrule
    Table memory budget per process & 3 GB \\
    Ladder tiers; total budget & 2M, $\times 4$, up to 32M; 384M \\
    Initial subtrees per process & 256 \\
    Steal share; reserve; cap & half; 64; 2048 \\
    Poll interval & 512 expansions \\
    \sabre seeds, warm start and baseline & 100 \\
    \bottomrule
  \end{tabular}}
\end{table}

\subsubsection{Protocol}
\label{subsubsec:evaluation-protocol}
We evaluate exact solvers under a fixed wall-clock budget using two complementary criteria: \emph{reach}, the number of instances for which optimality is certified, and \emph{speed}, the time required to obtain these certificates.
The evaluation addresses two research questions:

\textbf{RQ1.}~How does \poqita compare with state-of-the-art exact \qm solvers in optimality certification and execution time, and to what extent does parallelization improve its performance?

\textbf{RQ2.}~How well does \poqita scale within a single compute node, and which components contribute most to its execution time?

Experiment~1 addresses RQ1 by comparing \poqita at three process counts against the three baselines on the benchmark suite, under a common wall-clock budget.
Experiment~2 addresses RQ2 through a single-node strong-scaling study of two challenging optimality proofs, complemented by an execution-time breakdown.

\subsection{Experiment 1: Comparison Against the Literature}
\label{subsec:evaluation-experiment_1}
Table~\ref{tab:exp1} reports the results of Experiment~1 on all 48 benchmark instances.
We evaluate \poqita with 1, 16, and 256 processes (the full node), keeping the binary and per-process configuration fixed across scales.
Every tool is allotted 7200~s of wall-clock time per instance; the baselines use the configurations of Section~\ref{subsubsec:evaluation-baselines} under a 100~GiB memory cap.
Each \poqita process uses a 3~GB memory budget for sizing its transposition tables (Table~\ref{tab:config}).

A dagger in Table~\ref{tab:exp1} marks root certification without main-tree expansion, although ladder construction may still be required.
Eleven instances are root-certified at every scale, seven by the preliminary embedding-chain check in under 0.1~s; the outcomes agree because root bounds are deterministic.
The \sabre warm-start time is excluded from \poqita's execution times and does not change any verdict.

\newcommand{\pqp}[1]{\mbox{POQitA\textsubscript{#1}}}
\begin{table*}[t]
  \caption{Experiment~1: optimality certification within a 7200~s wall-clock budget.
    $n$ denotes logical qubits, 2q two-qubit gates, and Opt.\ the certified minimum \SWAP count (dash if uncertified).
    \sabre reports a feasible \SWAP upper bound and heuristic runtime, excluded from \poqita's times.
    Exact-solver times end at the optimality verdict; \poqita's independent verification follows.
    TO denotes timeout and MO memory exhaustion.
    \pqp{$p$} uses $p$ processes; a dagger marks root certification without main-tree expansion; ${<}0.1$ means below 0.1~s.}
  \label{tab:exp1}
  \centering
  \scalebox{.71}{
  \setlength{\tabcolsep}{5pt}
  \begin{tabular}{@{}clrrrrrrrrrr@{}}
    \toprule
    \multirow{2}{*}[-0.55ex]{\textbf{Device}} & \multirow{2}{*}[-0.55ex]{\textbf{Circuit}} & \multirow{2}{*}[-0.55ex]{$\boldsymbol{n}$} & \multirow{2}{*}[-0.55ex]{\textbf{2q}} & \multicolumn{2}{c}{\textbf{\SWAP{}s}} & \multicolumn{6}{c}{\textbf{Time (s)}} \\
    \cmidrule(lr){5-6} \cmidrule(lr){7-12}
    & & & & \textbf{\sabre} & \textbf{Opt.} & \textbf{\sabre} & \textbf{\qsynth} & \textbf{Luteberget} & \textbf{\pqp{1}} & \textbf{\pqp{16}} & \textbf{\pqp{256}} \\
    \midrule
    \multirow{24}{*}{\rotatebox[origin=c]{90}{\falcon}} & qft\_n8 & 8 & 56 & 16 & 16 & 1.2 & TO & MO & 358\rlap{$^\dagger$} & 73.0\rlap{$^\dagger$} & 76.3\rlap{$^\dagger$} \\
     & qft\_n9 & 9 & 72 & 23 & 22 & 1.4 & TO & MO & 504 & 64.9 & 28.9 \\
     & qftentangled\_n8 & 8 & 63 & 19 & 18 & 1.3 & TO & MO & 383 & 54.2 & 46.6 \\
     & qftentangled\_n9 & 9 & 80 & 26 & 25 & 1.5 & TO & TO & TO & 1045 & 111 \\
     & qpeexact\_n8 & 8 & 56 & 18 & 16 & 1.1 & 850 & MO & 320 & 104 & 111 \\
     & qpeexact\_n9 & 9 & 70 & 22 & 22 & 1.3 & TO & MO & 430 & 46.4 & 26.4 \\
     & ae\_n8 & 8 & 65 & 22 & 19 & 1.3 & TO & MO & 371 & 51.9 & 41.2 \\
     & ae\_n9 & 9 & 84 & 30 & 28 & 1.7 & TO & MO & 1054 & 158 & 41.5 \\
     & qv\_n7\_s1 & 7 & 63 & 10 & 10 & 1.3 & 1315 & MO & 34.6 & 5.9 & 6.1 \\
     & qv\_n8\_s1 & 8 & 96 & 18 & 17 & 1.6 & TO & MO & TO & 783 & 231 \\
     & dj\_n26 & 26 & 25 & 20 & 16 & 1.1 & 234 & MO & TO & TO & 1831 \\
     & dj\_n27 & 27 & 26 & 22 & 17 & 1.1 & 271 & MO & TO & TO & TO \\
     & qaoa\_n10 & 10 & 30 & 7 & 7 & 0.9 & 2331 & MO & 126 & 62.5 & 60.5 \\
     & qaoa\_n12 & 12 & 36 & 10 & -- & 1.0 & TO & TO & TO & TO & TO \\
     & graphstate\_n10 & 10 & 15 & 7 & 7 & 0.9 & 2574 & MO & 88.3 & 60.8 & 54.4 \\
     & graphstate\_n12 & 12 & 18 & 10 & -- & 1.1 & TO & MO & TO & TO & TO \\
     & ghz\_n26 & 26 & 25 & 8 & 5 & 1.0 & TO & MO & TO & 128 & 109 \\
     & ghz\_n27 & 27 & 26 & 9 & 6 & 1.0 & TO & MO & TO & 686 & 242 \\
     & wstate\_n26 & 26 & 50 & 5 & 5 & 1.5 & TO & MO & 413 & 136 & 145 \\
     & wstate\_n27 & 27 & 52 & 6 & 6 & 1.6 & TO & MO & TO & 316 & 263 \\
     & mod\_mult\_55 & 9 & 40 & 13 & 12 & 1.0 & 177 & MO & 252 & 101 & 112 \\
     & rc\_adder\_6 & 14 & 71 & 21 & -- & 1.5 & TO & MO & TO & TO & TO \\
     & qubikos\_k02 & 27 & 200 & 2 & 2 & 4.0 & 0.7 & MO & ${<}0.1$\rlap{$^\dagger$} & ${<}0.1$\rlap{$^\dagger$} & ${<}0.1$\rlap{$^\dagger$} \\
     & qubikos\_k04 & 27 & 200 & 4 & 4 & 4.4 & 3.6 & MO & ${<}0.1$\rlap{$^\dagger$} & ${<}0.1$\rlap{$^\dagger$} & ${<}0.1$\rlap{$^\dagger$} \\
    \midrule
    \multirow{24}{*}{\rotatebox[origin=c]{90}{\sycamore}} & qft\_n8 & 8 & 56 & 9 & 9 & 1.5 & 5923 & MO & 833 & 89.7 & 88.9 \\
     & qft\_n9 & 9 & 72 & 13 & 12 & 1.7 & TO & MO & 2615 & 161 & 56.6 \\
     & qftentangled\_n8 & 8 & 63 & 11 & 10 & 1.6 & TO & MO & 460 & 75.8 & 65.7 \\
     & qftentangled\_n9 & 9 & 80 & 15 & 13 & 1.9 & TO & MO & TO & 293 & 70.9 \\
     & qpeexact\_n8 & 8 & 56 & 10 & 9 & 1.4 & 766 & MO & 552 & 84.5 & 87.9 \\
     & qpeexact\_n9 & 9 & 70 & 14 & 12 & 1.6 & TO & MO & 1273 & 115 & 44.3 \\
     & ae\_n8 & 8 & 65 & 10 & 10 & 1.6 & TO & MO & 497\rlap{$^\dagger$} & 89.8\rlap{$^\dagger$} & 92.2\rlap{$^\dagger$} \\
     & ae\_n9 & 9 & 84 & 15 & 13 & 1.8 & TO & MO & TO & 246 & 41.8 \\
     & qv\_n7\_s1 & 7 & 63 & 5 & 5 & 1.5 & 734 & MO & 22.4 & 9.3 & 10.1 \\
     & qv\_n8\_s1 & 8 & 96 & 6 & 6 & 1.9 & TO & MO & 561 & 148 & 85.1 \\
     & dj\_n26 & 26 & 25 & 11 & 8 & 1.4 & 1200 & MO & TO & TO & TO \\
     & dj\_n27 & 27 & 26 & 15 & 8 & 1.4 & 876 & MO & TO & TO & 3655 \\
     & qaoa\_n10 & 10 & 30 & 3 & 3 & 1.2 & 106 & MO & 124 & 63.1 & 71.4 \\
     & qaoa\_n12 & 12 & 36 & 2 & 2 & 1.3 & 10.6 & MO & 3.3\rlap{$^\dagger$} & 1.2\rlap{$^\dagger$} & 1.3\rlap{$^\dagger$} \\
     & graphstate\_n10 & 10 & 15 & 3 & 3 & 1.2 & 100 & MO & 81.5 & 70.6 & 79.5 \\
     & graphstate\_n12 & 12 & 18 & 2 & 2 & 1.3 & 8.1 & MO & 96.4 & 14.2 & 2.7 \\
     & ghz\_n26 & 26 & 25 & 0 & 0 & 13.8 & 0.2 & 37.9 & ${<}0.1$\rlap{$^\dagger$} & ${<}0.1$\rlap{$^\dagger$} & ${<}0.1$\rlap{$^\dagger$} \\
     & ghz\_n27 & 27 & 26 & 0 & 0 & 13.8 & 0.2 & 37.0 & ${<}0.1$\rlap{$^\dagger$} & ${<}0.1$\rlap{$^\dagger$} & ${<}0.1$\rlap{$^\dagger$} \\
     & wstate\_n26 & 26 & 50 & 0 & 0 & 12.9 & 0.3 & 39.2 & ${<}0.1$\rlap{$^\dagger$} & ${<}0.1$\rlap{$^\dagger$} & ${<}0.1$\rlap{$^\dagger$} \\
     & wstate\_n27 & 27 & 52 & 0 & 0 & 12.4 & 0.2 & 36.8 & ${<}0.1$\rlap{$^\dagger$} & ${<}0.1$\rlap{$^\dagger$} & ${<}0.1$\rlap{$^\dagger$} \\
     & mod\_mult\_55 & 9 & 40 & 6 & 6 & 1.4 & 128 & MO & 226\rlap{$^\dagger$} & 108\rlap{$^\dagger$} & 119\rlap{$^\dagger$} \\
     & rc\_adder\_6 & 14 & 71 & 8 & -- & 1.9 & TO & MO & TO & TO & TO \\
     & qubikos\_k02 & 54 & 400 & 9 & 2 & 18.5 & 3.1 & MO & TO & TO & TO \\
     & qubikos\_k04 & 54 & 400 & 4 & 4 & 18.4 & 58.2 & MO & ${<}0.1$\rlap{$^\dagger$} & ${<}0.1$\rlap{$^\dagger$} & ${<}0.1$\rlap{$^\dagger$} \\
    \midrule
    \multicolumn{6}{l}{Instances proven optimal} & & 25/48 & 4/48 & 32/48 & 39/48 & 41/48 \\
    \bottomrule
  \end{tabular}}
\end{table*}

\emph{Certified optima.} Table~\ref{tab:exp1} shows that \poqita certifies 32 of the 48 optima on one core, 39 with 16 processes, and 41 on the full 256-core node, compared with 25 for \qsynth~\cite{shaik2024qsynth} and 4 for the solver of Luteberget \etal~\cite{luteberget2025exact}.
Importantly, \poqita outperforms the \sat-based solver even on one core, under equal wall-clock and core-hour budgets.
At this scale, \poqita proves more optima than \qsynth in six of the twelve circuit families and fewer in two; with 16 processes or more, it leads in seven families.
The 16-process configuration already certifies 36 of its 39 optima in under ten minutes, with a median execution time of 73~s, while the full node adds two further proofs.
All exact solvers certify more optima on \sycamore than on \falcon, consistent with its denser coupling graph (average degree 3.3 versus 2.1).

\emph{Benefits of parallelism.} Nine instances that \poqita could not certify on one core become solvable in parallel.
Seven are certified with 16 processes, at costs of 0.6 to 4.6 core-hours each: qftentangled\_n9 on both devices, ae\_n9 on \sycamore, and qv\_n8\_s1, ghz\_n26, ghz\_n27, and wstate\_n27 on \falcon; \qsynth times out on all seven.
The remaining two, dj\_n26 on \falcon and dj\_n27 on \sycamore, are certified only with 256 processes, in 1831 and 3655~s (130 and 260 core-hours), respectively.
For these two instances, \qsynth remains more efficient, certifying them on one core in 234 and 876~s, respectively.
Parallelism also reduces execution time: across the 21 instances requiring search on one core, median speedups reach $6\times$ with 16 processes and $7\times$ with 256 processes.
The additional benefit of 256 processes is concentrated in the hardest instances, as tail-oracle ladder preprocessing increasingly limits overall speedup, as examined in Section~\ref{subsec:evaluation-experiment_2}.

\emph{Weak warm starts.} Three instances are certified only by \qsynth at all tested scales: dj\_n27 on \falcon, as well as dj\_n26 and qubikos\_k02 on \sycamore.
In each case, the \sabre witness exceeds the optimum by 3 to 7 \SWAP{}s, leaving \poqita with a relatively loose initial upper bound.
For qubikos\_k02, \sabre produces a 9-\SWAP solution against a planted optimum of 2, which also matches the root lower bound; even with 256 processes, \poqita fails to find an optimal routing within the time budget.
These cases illustrate a limitation of \poqita: when the initial witness is far from optimal, the search must discover a better solution to tighten the incumbent, whereas \qsynth's incremental \sat-based approach succeeds within the same budget.

\emph{Agreement of certified optima.} Whenever multiple exact solvers certify an optimum, they report the same \SWAP count: this holds for the 22 instances solved by both \poqita and \qsynth, including the four also solved by Luteberget \etal
The certified QUBIKOS results likewise match their optima known by construction.

\emph{Execution times.} Among the 20 instances certified by both \poqita on one process and \qsynth, \poqita is faster on 16: seven in under 0.1~s and the remaining nine by factors of 1.2 to 38.
It is slower on the other four by factors of 1.2 to 12.
With 16 processes, \poqita is faster on 19 of these 20 instances by up to 223 times and is slower on one by a factor of 1.8.
At 256 processes, the number of jointly certified instances rises to 22; \poqita is faster on 20 by up to 216 times, but slower on the two dj instances by factors of 7.8 and 4.2.

\emph{Comparison with prior \bb.} The solver of Luteberget \etal certifies only the four zero-\SWAP instances (ghz and wstate on \sycamore), exhausting the 100~GiB memory cap within one hour on 42 of the remaining 44 instances.
Its best-first search retains non-dominated nodes in memory, causing memory usage to grow with the search tree, whereas \poqita combines depth-first exploration with a capped transposition table, limiting memory growth at the cost of potential re-expansions.
On one core, \poqita certifies 32 optima against four for its closest \bb predecessor, highlighting the benefits of its problem-specific search design, particularly the bounding procedure of Section~\ref{subsec:framework-bb_for_qls}.
The solver of Luteberget \etal also supports depth minimization, an objective outside the scope of this paper.

\emph{Unresolved instances.} Four instances remain uncertified by every evaluated exact solver: graphstate\_n12 and qaoa\_n12 on \falcon, and rc\_adder\_6 on both devices.
For all four, \poqita's global lower bound remains at its root value despite generating 0.8 to 1.5 trillion search nodes with 256 processes, indicating that stronger bounding operators are needed to extend its reach to these instances.

\emph{State-of-the-art positioning.} On this benchmark, \poqita establishes itself as a state-of-the-art exact solver for minimum-\SWAP \qm, certifying more optima than the \sat solver at every evaluated scale, including on one core, and outperforming it in execution time on most jointly certified instances.
Under the common 7200~s per-instance budget, \poqita certifies 19 optima beyond those established by the two evaluated exact baselines.

\subsection{Experiment 2: Strong-Scaling Evaluation}
\label{subsec:evaluation-experiment_2}
Tables~\ref{tab:exp2-intra} and~\ref{tab:exp2-profile} report the strong-scaling results and execution-time profiles of two \falcon instances, dj\_n26 and qv\_n8\_s1, using $p \in \{1, 8, 16, 32, 64, 128, 256\}$ processes on a single compute node.
The former requires a sufficiently long optimality proof to study scaling across the full range, while the latter highlights the growing relative cost of the tail-oracle ladder at large process counts.
Each run is seeded with a certified optimal circuit, eliminating differences in incumbent discovery across scales and allowing us to focus on the effects of duplicate exploration and aggregate transposition-table capacity, as discussed in Section~\ref{subsec:framework-parallelization}.
Unlike Experiment~1, these runs continue until the seeded optimum is certified, exceeding the 7200~s comparison budget when necessary.
Each configuration is repeated five times, with medians reported and exclusive access to the compute node; up to 128 processes occupy a single socket, with eight sharing each L3 cache.
The search and tail-oracle ladder phases are timed separately; all scaling ratios in Table~\ref{tab:exp2-intra} concern the search phase, whereas Table~\ref{tab:exp2-profile} profiles the full execution.

The profile in Table~\ref{tab:exp2-profile} partitions total process-time ($p$ times wall-clock time) into tail-oracle ladder, expansion, messaging, idle time, termination, and initial distribution.
Expansion is residual search computation after subtracting other search categories from each process's time; it chiefly covers branching, bounding, and fathoming (Algorithm~\ref{alg:expand}).
Messaging covers requests and replies, idle time covers empty local pools while others search, termination follows the last expansion, and distribution assigns the initial subtrees.
Summing each process's residual yields aggregate expansion process-time.
Search speedup is sequential search wall-clock time divided by parallel search time, and efficiency further divides by $p$.
Search overhead compares generated nodes with the one-process count; throughput efficiency multiplies efficiency by this overhead to compare node-generation rates per unit of total search process-time.
The rate ratio instead compares generated nodes per unit of aggregate expansion process-time with the one-process rate, excluding coordination and idle time.

\begin{table*}[t]
  \caption{Experiment~2: single-node strong scaling on two \falcon instances (medians of five runs).
    Search and Ladder report phase times in seconds.
    All ratios refer to the search phase: speedup relative to one process; efficiency (speedup divided by $p$); overhead (generated nodes relative to one process); throughput efficiency (efficiency multiplied by overhead); and rate ratio (generated nodes per unit of expansion process-time, relative to one process).}
  \label{tab:exp2-intra}
  \centering
  \scalebox{.75}{
  \setlength{\tabcolsep}{4pt}
  \begin{tabular}{@{}rrrrrrrrrrrrrrr@{}}
    \toprule
    \multirow{2}{*}[-0.55ex]{$\boldsymbol{p}$} & \multicolumn{7}{c}{\textbf{dj\_n26}} & \multicolumn{7}{c}{\textbf{qv\_n8\_s1}} \\
    \cmidrule(lr){2-8} \cmidrule(lr){9-15}
    & \textbf{Search (s)} & \textbf{Ladder (s)} & \textbf{Speedup} & \textbf{Eff.} & \textbf{Overhead} & \textbf{Thr.~eff.} & \textbf{Rate ratio} & \textbf{Search (s)} & \textbf{Ladder (s)} & \textbf{Speedup} & \textbf{Eff.} & \textbf{Overhead} & \textbf{Thr.~eff.} & \textbf{Rate ratio} \\
    \midrule
    1 & 144634 & 582 & 1.0 & 1.00 & 1.00 & 1.00 & 1.00 & 90486 & 931 & 1.0 & 1.00 & 1.00 & 1.00 & 1.00 \\
    8 & 24023 & 138 & 6.0 & 0.75 & 1.12 & 0.85 & 0.84 & 2031 & 235 & 44.6 & 5.57 & 0.16 & 0.88 & 0.88 \\
    16 & 10280 & 120 & 14.1 & 0.88 & 0.95 & 0.83 & 0.83 & 582 & 125 & 155.5 & 9.72 & 0.07 & 0.69 & 0.69 \\
    32 & 2620 & 125 & 55.2 & 1.73 & 0.46 & 0.79 & 0.80 & 417 & 114 & 216.9 & 6.78 & 0.09 & 0.64 & 0.64 \\
    64 & 1019 & 127 & 142.0 & 2.22 & 0.35 & 0.77 & 0.77 & 292 & 112 & 309.4 & 4.83 & 0.14 & 0.66 & 0.66 \\
    128 & 425 & 138 & 340.2 & 2.66 & 0.25 & 0.66 & 0.66 & 184 & 125 & 491.9 & 3.84 & 0.16 & 0.63 & 0.63 \\
    256 & 235 & 136 & 616.5 & 2.41 & 0.26 & 0.62 & 0.62 & 105 & 120 & 861.7 & 3.37 & 0.19 & 0.65 & 0.66 \\
    \bottomrule
  \end{tabular}}
\end{table*}

\begin{table*}[t]
  \caption{Execution-time profile for Experiment~2, expressed as percentages of total process-time across all $p$ processes, including the tail-oracle ladder.
    The six categories are mutually exclusive; Termin.\ and Distrib.\ denote termination and initial distribution, respectively.}
  \label{tab:exp2-profile}
  \centering
  \scalebox{.75}{
  \setlength{\tabcolsep}{4pt}
  \begin{tabular}{@{}rrrrrrrrrrrrr@{}}
    \toprule
    \multirow{2}{*}[-0.55ex]{$\boldsymbol{p}$} & \multicolumn{6}{c}{\textbf{dj\_n26}} & \multicolumn{6}{c}{\textbf{qv\_n8\_s1}} \\
    \cmidrule(lr){2-7} \cmidrule(lr){8-13}
    & \textbf{Ladder} & \textbf{Expansion} & \textbf{Messaging} & \textbf{Idle} & \textbf{Termin.} & \textbf{Distrib.} & \textbf{Ladder} & \textbf{Expansion} & \textbf{Messaging} & \textbf{Idle} & \textbf{Termin.} & \textbf{Distrib.} \\
    \midrule
    1 & 0.4 & 99.4 & 0.1 & 0.0 & 0.0 & 0.0 & 1.0 & 98.9 & 0.1 & 0.0 & 0.0 & 0.0 \\
    8 & 0.6 & 99.3 & 0.1 & 0.0 & 0.0 & 0.0 & 10.4 & 89.5 & 0.1 & 0.0 & 0.0 & 0.0 \\
    16 & 1.2 & 98.7 & 0.2 & 0.0 & 0.0 & 0.0 & 17.7 & 82.2 & 0.1 & 0.0 & 0.0 & 0.0 \\
    32 & 4.5 & 95.2 & 0.2 & 0.0 & 0.0 & 0.0 & 21.5 & 78.3 & 0.1 & 0.1 & 0.0 & 0.0 \\
    64 & 11.0 & 88.7 & 0.2 & 0.1 & 0.0 & 0.0 & 27.8 & 72.0 & 0.1 & 0.1 & 0.0 & 0.0 \\
    128 & 24.6 & 75.0 & 0.2 & 0.2 & 0.0 & 0.0 & 40.5 & 59.1 & 0.1 & 0.1 & 0.1 & 0.0 \\
    256 & 36.3 & 63.1 & 0.2 & 0.2 & 0.1 & 0.0 & 53.3 & 46.2 & 0.1 & 0.1 & 0.2 & 0.1 \\
    \bottomrule
  \end{tabular}}
\end{table*}

\emph{Coordination overhead.} Messaging, idle time, termination, and initial distribution account for less than 1\% of total process-time at every scale on both instances (Table~\ref{tab:exp2-profile}).
Within the search phase, nearly all process-time is attributed to node expansion, indicating little directly measured overhead from asynchronous coordination and receiver-initiated work stealing (Section~\ref{subsec:framework-parallelization}), even at 256 processes.
Negligible idle time suggests that load imbalance and work-stealing latency are not dominant bottlenecks.
The remaining scaling effects arise from search work, expansion throughput, and tail-oracle construction, as examined below.

\emph{Superlinear search speedups.} At 256 processes, \poqita achieves search speedups of $616\times$ and $862\times$ on dj\_n26 and qv\_n8\_s1, with efficiencies of 2.41 and 3.37, respectively (Table~\ref{tab:exp2-intra}).
These superlinear efficiencies arise from reduced search work: generated-node counts fall to 0.26 and 0.19 of their one-process counts, outweighing reduced expansion throughput.
This behavior is consistent with private transposition tables (Section~\ref{subsec:framework-parallelization}): increased aggregate table capacity may reduce re-exploration, while cross-process duplicates have the opposite effect.
At eight processes, search overhead is 0.16 on qv\_n8\_s1 but 1.12 on dj\_n26.
Efficiency on qv\_n8\_s1 peaks at 9.72 with 16 processes, then falls to 3.37 at 256; on dj\_n26, overhead falls below 1 at 16 processes, with superlinear efficiency from 32 onward.

\emph{Memory contention.} The expansion-rate ratio falls to 0.84 on dj\_n26 and 0.88 on qv\_n8\_s1 at eight processes, which share an L3 cache (Table~\ref{tab:exp2-intra}).
On qv\_n8\_s1, the ratio remains near 0.65 from 16 processes onward, whereas on dj\_n26 it declines to 0.77 at 64 processes and 0.66 at 128.
Increasing to 256 processes, thereby using the second socket and its memory channels, reduces the ratio only slightly on dj\_n26, to 0.62, and not at all on qv\_n8\_s1.
This behavior is consistent with memory-system contention: each process accesses a private, hash-indexed transposition table under a 3~GB memory budget, and concurrent lookups place pressure on shared caches and memory channels.
Since nearly all search process-time is spent expanding nodes, throughput efficiency closely tracks the rate ratio at 256 processes: 0.62 for both on dj\_n26 and 0.65 versus 0.66 on qv\_n8\_s1.

\emph{Tail-oracle bottleneck.} The tail-oracle ladder benefits substantially from the first eight processes, decreasing from 582 to 138~s on dj\_n26 and from 931 to 235~s on qv\_n8\_s1, and remains between 112 and 138~s from 16 processes onward (Table~\ref{tab:exp2-intra}).
At 256 processes, it accounts for 36\% and 53\% of total process-time, respectively (Table~\ref{tab:exp2-profile}).
Consequently, the overall speedups, including the ladder and search phases, reach $392\times$ and $407\times$, compared with search-only speedups of $616\times$ and $862\times$.
Nevertheless, the proof of dj\_n26 decreases from 40.3 hours on one process to 370~s on the full node, completing in just over six minutes.
These results identify tail-oracle construction, rather than parallel search coordination, as the principal remaining limitation to end-to-end scaling at 256 processes.

\section{Conclusion and Perspectives}
\label{sec:conclusion}
This paper presented \poqita, an exact \bb solver for minimum-\SWAP \qm with problem-specific search operators, and its asynchronous parallelization from one core to a full compute node.
On 48 benchmark instances across two devices, under a two-hour budget per instance, \poqita certified 32 optima on one core against 25 for the state-of-the-art \sat-based exact \qm solver, outperforming it in execution time on most jointly certified instances.
With 16 and 256 processes, it certified 39 and 41 optima, respectively; 19 of the latter were not certified by either evaluated exact baseline under the same budget.
In answer to RQ1, these results show that problem-specific \bb can outperform the \sat-based state of the art even on one core, while efficient single-node parallelization extends optimality certification to additional instances.
In answer to RQ2, strong-scaling measurements on two challenging instances reveal superlinear search speedups through reduced search work, with directly measured coordination overhead below 1\% of total process-time and the tail-oracle ladder emerging as the principal limitation to end-to-end scaling at 256 processes.

Several directions emerge from these results.
A depth-optimal variant of \poqita is under investigation, with bi-objective \bb minimizing \SWAP count and circuit depth as an extension.
Within sequential search, stronger bounds could extend certification to unresolved instances, while improved warm starts using validated heuristic candidates could tighten initial upper bounds.
Hash-partitioned transposition tables could reduce redundant exploration at the cost of additional communication.
To extend these gains beyond a single compute node, we are investigating distributed execution and further parallelization of the tail-oracle ladder.
Finally, the benchmark suite and its independently verified certified records will be released as reference data for exact \qm.

\ifanonymous
\else
\section*{Acknowledgments}
This research was funded by the Agence Nationale de la Recherche under the EquipEx+ MesoNET project [grant number ANR-21-ESRE-0051] and the SEQO project [grant number (TBD)].

Experiments presented in this paper were carried out using Grid'5000, one of the precursor infrastructures of the SLICES-FR testbed, operated by a scientific interest group including 14 major French academic institutes and Universities (see \url{https://slices-fr.eu/}).
\fi

\bibliographystyle{IEEEtran}
\bibliography{IEEEabrv, sections/ref}

\appendices
\section{Proof Sketches}
\label{app:proofs}
\begin{proof}[Proof sketch of Lemma~\ref{lem:headtail}]
Each \SWAP can reduce the distance between the two qubits of $g$ by at most one, while executing $g$ requires them to be adjacent; thus, at least $(d_{\pi_v}(g) - 1)^{+}$ \SWAP{}s are needed before its execution.
For the tail, the operations of a completion of $v$ that follow $g$, without the executions of gates outside $\mathrm{cone}(g)$, execute every gate in $\mathrm{cone}(g)$ in a valid order, starting from the assignment reached at $g$.
They therefore constitute a feasible solution to the cone instance, requiring at least its optimum, and hence at least $\mathrm{tail}(g)$, \SWAP{}s.
Since the head and tail concern disjoint portions of the completion, their lower bounds can be added, and taking the maximum over all pending gates, as in~\eqref{eq:headtail}, establishes the result.
The table entries are lower bounds on the optima of their cones.
The embedding-chain bound, which also provides the initial entries of the table, assigns each restart gate $b$ a level: the first one has level one if it cannot be embedded together with the pending gates on which it depends, and zero otherwise; the level of a later one is at least that of every earlier restart gate on which it depends, and exceeds by one that of the previous restart gate $b'$ when $b$ depends on $b'$ and the gates lying between them in the dependency order, both included, cannot be embedded together.
The bound is the largest level, or one if the chain breaks and every level is zero.
Let $\sigma(g)$ be the number of \SWAP{}s preceding $g$ in a completion; $\sigma$ cannot decrease along dependencies, and gates executed with no \SWAP between them embed together into the coupling graph.
Hence $\sigma(b) \geq \sigma(b') + 1$ in the latter case, since the gates lying between $b'$ and $b$ all execute between them, and $\sigma(b) \geq 1$ in the former: by induction along the scan, each level is a lower bound on $\sigma$ at its restart gate, and a chain that breaks requires one \SWAP.
For the ladder, a cone solve reads only entries of strictly smaller cones and returns its optimum or the lower bound of Proposition~\ref{prop:certificate}: induction on the cone size.
\end{proof}

\begin{proof}[Proof sketch of Theorem~\ref{thm:runmerge}]
Call a node \emph{retained} if Algorithm~\ref{alg:expand} returned it in $K$, the root included, and \emph{completion} of a node $v$ any sequence of placements, gate executions (as soon as possible) and \SWAP{}s on edges holding an assigned qubit that turns its partial circuit into a feasible solution, canonical at $v$ or not.
We claim that, once the search is exhausted, $\ub \leq s(v) + \ell$ for every retained node $v$ and every completion of $v$ with $\ell$ \SWAP{}s and $s(v) + \ell$ below the structural cap (at the empty root, those starting with a generated placement).
The proof is by induction on the number of gates pending at $v$, then on the opening \SWAP run of the completion, ordered so that replacing an edge index by larger ones decreases it.
The search being exhausted, $v$ was fathomed, and $\ub \leq s(v) + h(v) \leq s(v) + \ell$ by Lemma~\ref{lem:headtail}, or expanded.
A child $c$ constructed then is fathomed, and then $\ub \leq s(c) + h(c)$; or it is a solution, and then $\ub \leq s(c)$; or it is retained; or the table holds its state at a cost at most $s(c)$, recorded for a retained node or for a solution.
Hence, for any completion of $c$, either the claimed inequality holds or the same sequence is a completion of a retained node $c'$ with the state of $c$ and $s(c') \leq s(c)$: alternative $(\ast)$.

If the completion of $v$ starts with a placement, the corresponding child is constructed when $v$ is expanded, and $(\ast)$ gives the claim, directly or by induction.
Otherwise, let $x$ be its first \SWAP, and walk back from $v$ along the \SWAP run leading to it, past the \SWAP{}s that are disjoint from $x$ and have a larger edge index.
The walk stops (i) at a \SWAP on the edge of $x$, which cancels $x$ since the \SWAP{}s walked past commute with both: followed by the rest of the completion, they form a completion, two \SWAP{}s shorter, of the retained node preceding the cancelled \SWAP; or (ii) at a node $u$ where $x$ is canonical, at the latest at the start of the run, where no ordering constraint applies: the child of $u$ by $x$ was constructed, and the \SWAP{}s walked past, followed by the rest, form a completion of it at the same total cost, to which $(\ast)$ applies.
In both cases the cost has not increased, and either fewer gates are pending or the opening run has decreased: the induction applies.
Applied to the root and to an optimal solution, the claim gives $\ub$ at most the optimum.
\end{proof}

\begin{proof}[Proof sketch of Proposition~\ref{prop:certificate}]
For every feasible solution, the root has a completion, in the sense of the previous proof, of no greater cost.
Under lazy assignment, a qubit's position need only be fixed when its first gate requires it, and executing a ready gate as soon as its qubits are adjacent cannot increase the \SWAP count.
At the empty root, an automorphism of the coupling graph maps the solution to one of equal cost whose first placement is generated, and an optimal solution lies below the structural cap.
The search tree is finite, as the cap limits the \SWAP{}s and every execution advances the circuit.
By the claim of that proof, an exhausted search ends with $\ub$ at most the optimum, so the incumbent is optimal; the same holds as soon as it meets the root lower bound, admissible by Lemma~\ref{lem:headtail} and the argument that closes its proof.
If the search is stopped, the induction of that proof, followed from the root, names at each step a retained node with a completion of total cost at most the optimum, and ends with $\ub$ at most the optimum or at a node $v$ that is still open.
In the latter case $s(v) + h(v)$ is at most the optimum by Lemma~\ref{lem:headtail}: hence the stated bound.
\end{proof}

\newpage
\section{Coupling Graphs}
\label{app:devices}
\begin{figure}[!h]
  \centering
  \begin{subfigure}[b]{0.533\linewidth}
    \centering
    \includegraphics[width=\linewidth]{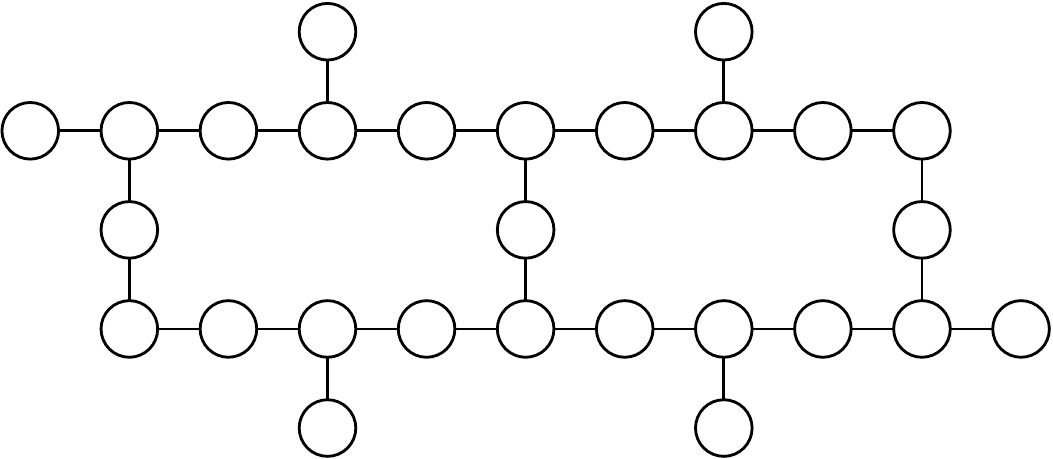}
    \caption{Falcon (27 qubits)}
    \label{fig:falcon}
  \end{subfigure}\hfill
  \begin{subfigure}[b]{0.425\linewidth}
    \centering
    \includegraphics[width=\linewidth]{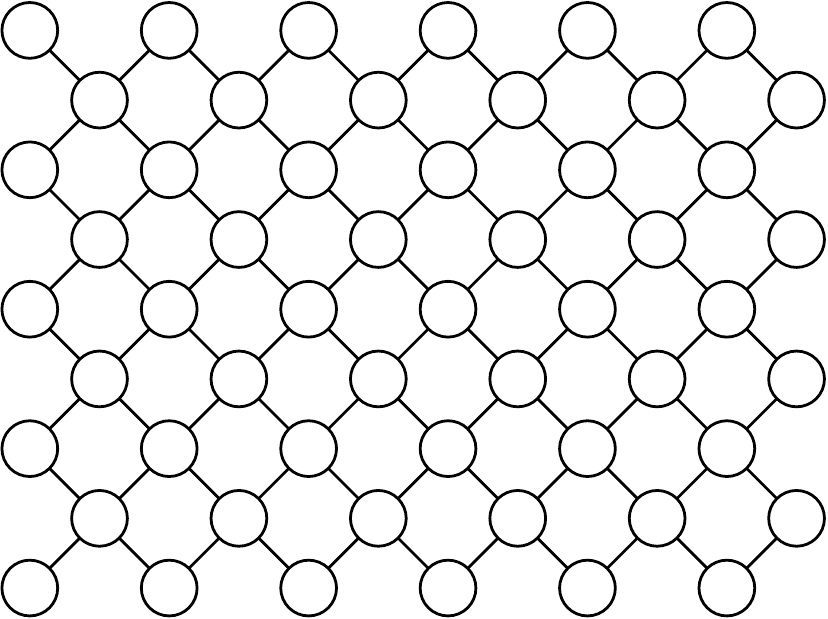}
    \caption{Sycamore (54 qubits)}
    \label{fig:sycamore}
  \end{subfigure}
  \caption{Coupling graphs of the two target devices used in the evaluation.}
  \label{fig:devices}
\end{figure}

\end{document}